# Measurement method of (n, γ) reaction cross section based on gamma total absorption facility[*]

LUAN Guangyuan[1], ZHANG Qiwei[1, *], WU Hongyi[1, *], LUO Haotian[1], WANG Xiaoyu[1], CHEN Xuanbo[1], WANG Yuqing[1], JI Yutong[1], HE Guozhu[1], REN Jie[1], HUANG Hanxiong[1], RUAN Xichao[1], BAO Jie[1], JIANG Wei[2, 3], FAN Ruirui[2, 3], ZHU Xinghua[4]

1. Key Laboratory of Nuclear Data, China Institute of Atomic Energy, Beijing 102413, China
2. Institute of High Energy Physics, Chinese Academy of Sciences, Beijing 100049, China
3. Spallation Neutron Source Science Center, Dongguan 523803, China
4. Huaneng Shandong Shidao Bay Nuclear Power Co., Ltd., Rongcheng 264312, China

## Abstract

To fill the gap in domestic experimental data on neutron radiative capture reactions, the Key Laboratory of Nuclear Data at China Institute of Atomic Energy has developed a gamma-ray total absorption facility (GTAF), which consists of 40 $BaF_2$ detection units. Excluding the two units for neutron beam entrance and exit, the $BaF_2$ crystals form a spherical shell with an outer radius of 25 cm and an inner radius of 10 cm, covering approximately 95.2% of the solid angle and enabling nearly full-absorption measurements of $\gamma$-rays. In 2019, the facility was relocated to the back-streaming white neutron source of the China Spallation Neutron Source (CSNS), where research on neutron radiative capture cross section measurement methods was carried out.

After capturing a neutron, the nuclide forms an excited compound nucleus. The GTAF

[*]The paper is an English translated version of the original Chinese paper published in ActaPhysicaSinica. Please cite the paper as:LUAN Guangyuan[1], ZHANG Qiwei[1, *], WU Hongyi[1, *], LUO Haotian[1], WANG Xiaoyu[1], CHEN Xuanbo[1], WANG Yuqing[1], JI Yutong[1], HE Guozhu[1], REN Jie[1], HUANG Hanxiong[1], RUAN Xichao[1], BAO Jie[1], JIANG Wei[2, 3], FAN Ruirui[2, 3], ZHU Xinghua[4]， **Measurement method of (n, γ) reaction cross section based on gamma total absorption facility**.*Acta Phys. Sin.*, 2026, 75(12):120103.doi:10.7498/aps.75.20260131

measures the cascade $\gamma$-rays emitted during the de-excitation of the compound nucleus, records $(n, \gamma)$ reaction events, and determines the energy of the incident neutrons causing the reaction using the time-of-flight method. Comprehensive analysis of multiple experimental measurements on $^{197}Au$ sample verified the long-term stability of the energy resolution of the $BaF_2$ detector units and established the experimental conditions for online measurements: a coincidence time window of 64 ns, a multiplicity of $M_\gamma \geqslant 2$, a summed $\gamma$-ray energy threshold of 3.5 MeV $\leqslant E_{sum} \leqslant$ 8 MeV, and a standard neutron beam spot size of $\phi 30$ mm. These conditions were adopted to reduce backgrounds from electronic noise, natural environmental radiation, and $(n, \gamma)$ reactions in other materials.

To further suppress backgrounds caused by scattered neutrons at the sample position, the vacuum pipe and a matching neutron absorber made of boron-loaded polyethylene were designed and optimized. Quantitative analysis of neutron sensitivity, together with comparisons to experimental data obtained under air conditions, verified the effectiveness of the vacuum pipe and neutron absorber configuration. The neutron sensitivity of the measured results remained nearly constant as the accelerator beam power increased. It was expected that the future upgrade of the CSNS Phase-II accelerator to 500 kW will not significantly affect the signal-to-background ratio of online experiments. Given the sample size of $\phi 40$ mm, measurements confirmed that using the standard $\phi 30$ mm neutron beam spot results in low neutron sensitivity. Under two experimental conditions-measurement in air and measurement with an aluminum-alloy vacuum pipe and a matching neutron absorber-several background components in the $^{197}Au$ experimental data were subtracted separately. Using the saturated resonance peak normalization method combined with the Back-n neutron energy spectrum, preliminary results of the $(n, \gamma)$ reaction yield spectra and cross sections were obtained. Comparisons show that the vacuum pipe and a matching neutron absorber significantly improve the signal-to-background ratio, yielding experimental results closer to evaluated data; this configuration will therefore be adopted in subsequent experiments.<title/> At present, the experimental cross sections of $^{197}Au$ measured by the GTAF are in good agreement with the Evaluated Nuclear Data File (ENDF) in the resolved resonance region, verifying the reliability of the facility and measurement method. Future plans to optimize the data processing include: correcting the detection efficiency $\varepsilon$ for different incident neutron energies by combining Monte Carlo simulations with experimental measurements; reducing uncertainties induced by the double-bunch neutron beam using unfolding algorithms, applying corrections for multiple scattering effects, and analyzing resonance parameters of the $^{197}Au(n, \gamma)$ reaction with the SAMMY code to obtain more precise cross sections; conducting a quantitative uncertainty analysis component by component to determine the total uncertainty of the $^{197}Au(n, \gamma)$ cross section data.

The GTAF offers the advantage of nearly $4\pi$ solid-angle coverage and full $\gamma$-ray absorption, making it well-suited for measuring $(n, \gamma)$ cross sections of small samples and nuclides with small cross sections—especially fissile nuclides such as $^{235}U$ and $^{239}Pu$. It facilitates the use of anti-coincidence techniques to subtract backgrounds from fission reactions, providing important experimental data support for the development of the domestic nuclear industry.

# 1 Introduction

Neutron radiative capture reactions, or (n, γ) reactions, provide cross-section data that constitute key nuclear data for the design of advanced nuclear reactors and accelerator-driven subcritical systems[1-5]. These data are also essential for studying galactic evolution in nuclear astrophysics and for applications involving medical radioisotopes. High-precision (n, γ) reaction cross-section data hold significant importance for fundamental nuclear physics research and nuclear energy applications[6,7].

Since the 1960s, international researchers have developed a series of detection devices based on the time-of-flight (TOF) method[8-18] to measure neutron radiative capture reaction cross-sections using the prompt gamma-ray technique. Due to the high neutron sensitivity and low signal-to-background ratio of these detectors, the measurement data exhibit large uncertainties and certain discrepancies. $BaF_2$ crystals emit scintillation light with both fast and slow components. The fast component has a light decay time of 0.6 ns, offering excellent time resolution suitable for TOF measurements. Additionally, $BaF_2$ crystals demonstrate high detection efficiency for gamma rays and low neutron sensitivity. From the late 20th century to the early 21st century, the European Organization for Nuclear Research (CERN) constructed the Total Absorption Calorimeter (TAC) device containing 40 $BaF_2$ crystals[19,20]. The Los Alamos National Laboratory (LANL) in the United States built the Detector for Advanced Neutron Capture Experiments (DANCE) device containing 160 $BaF_2$ crystals[21-23]. These facilities measured neutron radiative capture cross-sections for fissile and radioactive nuclides using white neutron sources, achieving a series of high-level results[24,25]. However, the United States and Europe maintain protective barriers around key nuclear data for important nuclides. Due to the lack of high-quality detection devices and suitable neutron sources in China, researchers could only measure (n, γ) reaction cross-section data at a few monoenergetic points using activation methods. This limitation prevented the establishment of independent, controllable measurement methods and nuclear databases domestically. To break foreign data barriers and fill domestic gaps, the Key Laboratory of Nuclear Data at the China Institute of Atomic Energy began developing the first domestic Gamma Total Absorption Facility (GTAF) in 2008[26-28]. The laboratory conducted several $(n, \gamma)$ reaction cross-section measurement experiments on the HI-13 tandem accelerator. However, due to low neutron source intensity, the uncertainty of the experimental data exceeded 25%[29-31].

In 2018, the Back-n white neutron beamline at the China Spallation Neutron Source (CSNS) was successfully completed[32-35]. This milestone indicated that China possessed the experimental conditions for high-flux white neutron sources in the keV energy region. In this context, the gamma-ray total absorption facility (GTAF) device completed its relocation and commissioning to the Back-n beamline in 2019[36-38]. This paper summarizes the experimental results of multiple online measurements of the $^{197}Au(n, \gamma)$ reaction cross-section using the GTAF device. We conducted a series of studies, including long-term monitoring of detector performance, setting data acquisition system trigger conditions, upgrading experimental apparatus, exploring background suppression conditions, and improving data processing workflows. These efforts further refined the experimental method for measuring $(n, \gamma)$ reaction cross-sections using the GTAF device on the Back-n beamline. This work provides important methodological support for the subsequent precise measurement of $(n, \gamma)$ reaction cross-section data for important nuclides and for filling gaps in domestic databases.

# 2 Measurement Device and Principle

## 2.1 Back-n White Neutron Beamline

The China Spallation Neutron Source is the first proton accelerator-driven spallation neutron source in China. It operates in both single-bunch and double-bunch modes. The proton beam energy is 1.6 GeV, and the pulse frequency is 25 Hz. As shown in Figure 1, the Back-n white neutron beamline extracts a continuous-energy neutron beam in the -180° direction relative to the spallation target. The energy range spans from eV to hundreds of MeV. By adjusting the neutron shutter, Collimator 1, and Collimator 2 in the neutron transport line, various neutron beam spot sizes can be obtained in Experimental Hall 2. These include a diameter of 3 mm, a standard diameter of 30 mm, an irregular diameter of 40 mm, and a standard diameter of 60 mm. These options cater to online experiments with different requirements. The GTAF device is located in Experimental Hall 2. The neutron flight distance from the spallation target to the sample at the center of the detection device is 75.89 m. Experiments are conducted in the double-bunch operation mode.

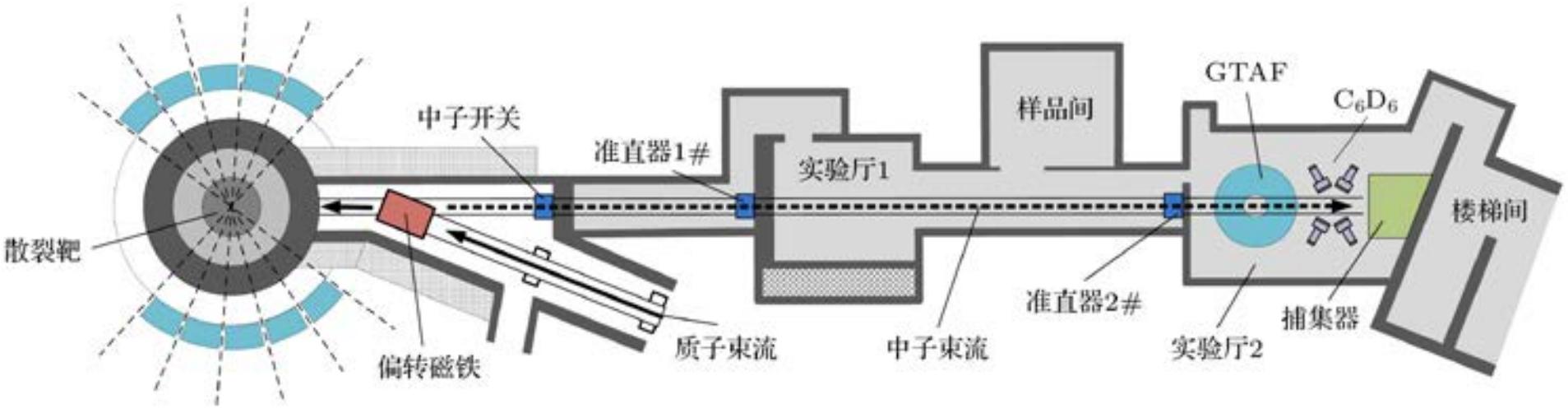

**Fig. 1 Experimental layout of Back-n.**

## 2.2 Gamma Total Absorption Facility (GTAF)

The detection array of the GTAF is divided into 42 modules based on the principle of equal solid angle. Excluding the two modules for neutron beam injection and exit, the remaining 40 $BaF_2$ crystals form a spherical shell with an outer radius of 25 cm and an inner radius of 10 cm. This configuration covers approximately 95.2% of the solid angle, enabling near-total absorption measurements of gamma rays. The $BaF_2$ crystals comprise 28 hexagonal frustums and 12 pentagonal frustums. Each crystal has a base diameter of 14 cm and a height of 15 cm. To enhance scintillation light collection efficiency, the crystal surfaces are wrapped with two layers of 2 μm thick Teflon and one layer of 1 μm thick aluminum foil, secured by black tape on the outermost layer. Optical silicone oil couples the crystal base to the photomultiplier tube (quartz glass window). Each assembly is encapsulated in an aluminum housing to form an independent detection unit and mounted on a support frame (see Figure 2).

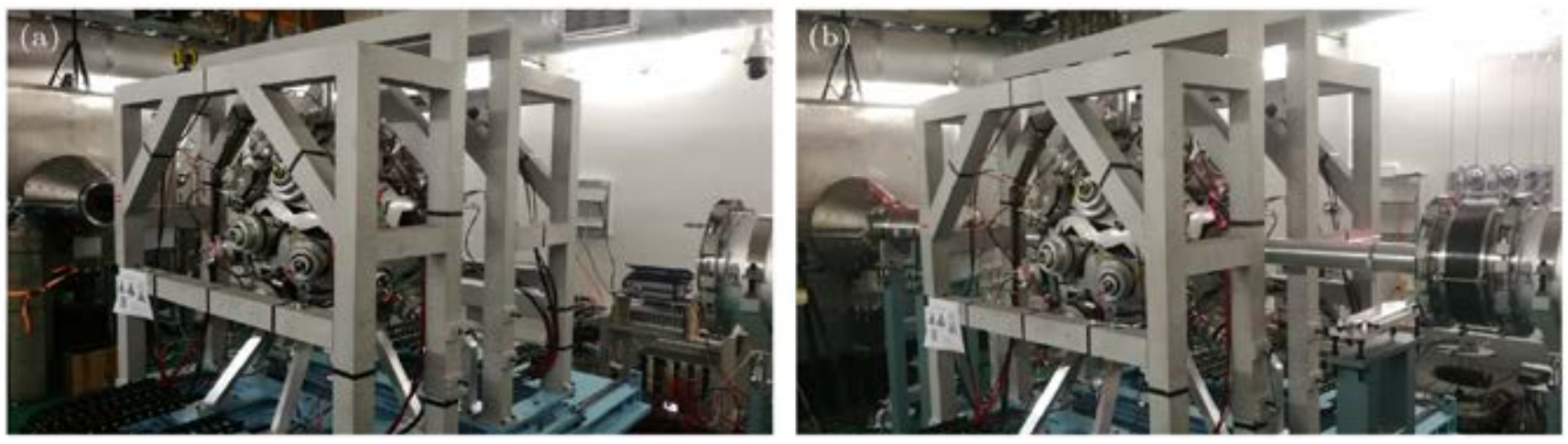

**Fig. 2 GTAF unit: (a) Sample in air; (b) sample inside the vacuum pipeline and neutron absorber.**

Based on the principle of neutron radiative capture, the sample under test at the center of the apparatus captures a neutron to form a compound nucleus in an excited state. This nucleus then de-excites to the ground state by emitting cascade $\gamma$ rays. The GTAF apparatus covers nearly $4\pi$ solid angle. Therefore, it records $(n,\gamma)$ reaction events by fully absorbing the de-excitation cascade $\gamma$ rays. The time-of-flight method is used to determine the energy of the incident neutrons that induced the reactions. To reduce the background generated by scattered neutrons, the GTAF apparatus incorporates a vacuum pipe and neutron absorbers at the sample position (see Figure 2(b)). These features are discussed in detail in Section 3.4.

## 2.3 Electronics and Data Acquisition System

The measurement experiment employed the common electronics developed by the University of Science and Technology of China for the Back-n beamline experimental terminal (Figure 3). The system consists of master and slave PXIe chassis. It achieves waveform digitization and trigger selection for 40 channels of $BaF_2$ detector unit signals through a Trigger Clock Module (TCM), a Signal Conditioning Module (SCM), and a Waveform Digitization Module (FDM). The chassis controller transmits waveform signals that meet the trigger conditions to the data acquisition system for recording via a gigabit network[39,40]. The sampling rate of the Waveform Digitization Module (FDM) is 1 GHz, with a resolution of 12 bit.

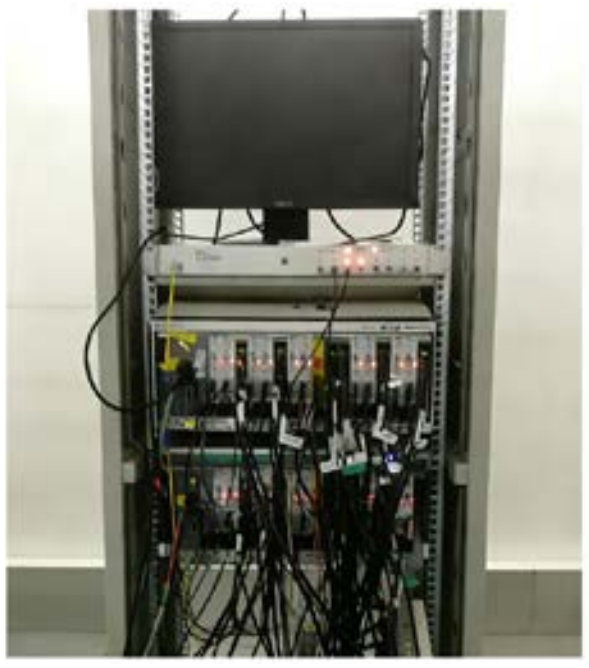

**Fig. 3 Common electronics and data acquisition system.**

## 2.4 Experimental Duration and Samples

The GTAF facility was relocated to the Back-n beamline in 2019. The detector support structure was re-machined, and the $BaF_2$ detection units were installed and commissioned. A series of online experiments investigated the measurement conditions for (n, γ) reaction cross-sections. Table 1 lists the specific experimental parameters, which are discussed in detail in subsequent sections.

The $^{197}Au(n, \gamma)$ reaction serves as the sole standard cross-section in the thermal neutron and 0.2-2.5 MeV energy regions. Consequently, most (n, γ) reaction cross-sections are determined through relative measurements based on this standard. To verify the reliability of the facility and measurement methodology, the GTAF facility selected $^{197}Au$ as the measurement sample, which has a natural abundance of 100%. Since $^{12}C$ undergoes negligible (n, γ) reactions and primarily exhibits elastic scattering below 1 MeV, data from the $^{nat}C$ (graphite) sample were measured to evaluate the background arising from sample-scattered neutrons. Lead (Pb) shares similar density and atomic number with gold (Au), resulting in comparable γ-ray scattering cross-sections. Data from the $^{nat}Pb$ sample were measured to assess the background generated by γ-rays within the neutron beam (see Table 2 for specific parameters). Additionally, data from an empty sample holder were measured to evaluate sample-independent background. All experimental data in this study were normalized using the proton beam intensity at the CSNS, with a single proton pulse at a beam power of 125 kW as the standard.

**Table 1** Experiments on the Back-n beam line with the GTAF.

| Date | Beam Power/kW | Beam Spot Diameter/mm | Vacuum Pipe | Neutron Absorber |
| --- | --- | --- | --- | --- |
| 2019.12 | 80 | 30/40 | None | None |
| 2021.05 | 100 | 30 | None | None |
| 2022.02 | 125 | 30 | None/Present | None/Present |
| 2023.04 | 140 | 3/30 | None/Present | None/Present |

**Table 2** Parameters of the measured samples.

| Sample | Density/(g·cm-3) | Diameter/mm | Thickness/mm |
| --- | --- | --- | --- |
| 197Au | 19.32 | 40 | 0.20 |
| natC | 2.25 | 40 | 1.08 |
| natPb | 11.34 | 40 | 1.18 |

## 2.5 Measurement Principle

The probability of neutron radiative capture reactions occurring within the sample defines the yield, which is calculated as follows:

$$Y_{\{\gamma\}(E_{\mathrm{n}})} = (C_{(E_{\mathrm{n}})} - B_{(E_{\mathrm{n}})})/(\varepsilon f \Phi_{\mathrm{n}(E_{\mathrm{n}})}), \tag{1}$$

In the equation, $Y_{\{\gamma\}(E_{\mathrm{n}})}$ denotes the (n, γ) reaction yield. $C_{(E_{\mathrm{n}})}$ and $B_{(E_{\mathrm{n}})}$ represent the total counts and background counts, respectively, for the sample measured by the GTAF facility. $\Phi_{\mathrm{n}(E_{\mathrm{n}})}$ is the incident neutron flux, $f$ is the fraction of the neutron beam passing through the sample, and $\varepsilon$ is the detection efficiency for measuring capture reaction events. Both $f$ and $\varepsilon$ are independent of the incident neutron energy within the measured energy range. The value of $\varepsilon$ depends on the selection of multiplicity and sum-energy thresholds, while the variation in the neutron beam spot shape with neutron energy is minimal[35]. During data processing, absolute normalization is achieved using the 4.9 eV saturation resonance of $^{197}\mathrm{Au}$. Consequently, only the relative relationship between the incident neutron flux and energy is required, eliminating the need for absolute values.

After determining the normalization coefficient $N$ via the saturation resonance method, the (n, γ) reaction yield is given by

$$Y_{\gamma(E_{\mathrm{n}})} = N(C_{(E_{\mathrm{n}})} - B_{(E_{\mathrm{n}})})/\Phi_{\mathrm{n}(E_{\mathrm{n}})}, \tag{2}$$

The incident neutron energy $E_{\mathrm{n}}$ is determined by the time-of-flight method (without considering relativistic effects):

$$E_{\mathrm{n}} = (72.2977L/T_{\mathrm{n}})^2. \tag{3}$$

Here, $E_{\mathrm{n}}$ is in MeV, $L$ is the neutron flight distance to the sample of 75.89 m, and $T_{\mathrm{n}}$ is the neutron flight time for the (n, γ) reaction (in ns). The following relationship exists:

$$T_{\mathrm{n}} = (T_{\{\gamma\}\,\mathrm{n}} - T_{\{\gamma\}\,\mathrm{f}}) + L_0/c, \tag{4}$$

In the equation, $T_{\gamma\,\mathrm{n}}$ denotes the time at which the $BaF_2$ detection unit measures the cascade γ-rays emitted from the (n, γ) reaction. $T_{\gamma\,\mathrm{f}}$ represents the measured γ-flash time, which is generated after the proton beam reacts with the spallation target. $L_0$ is the distance from the spallation target to the $BaF_2$ detection unit for the γ-flash, which is approximately equal to $L$. The symbol $c$ represents the speed of light.

# 3 Investigation of Experimental Conditions

## 3.1 Energy Resolution of the Detector

When the GTAF facility was first constructed in 2008, the energy resolution of its 40-channel $BaF_2$ detection units was 14% ± 2% at 0.662 MeV[41]. Subsequently, the energy resolution deteriorated significantly[42,43]. The primary reasons for this degradation are as follows: 1) The silicone oil coupling the crystal to the photomultiplier tube flows slowly, creating air gaps that reduce the light collection efficiency of the photomultiplier tube; 2) The reflective layer gradually loosens over time and fails to adhere completely to the crystal surface, thereby impairing the reflection of scintillation light; 3) Long-term tracking and in-depth studies by Hamamatsu Corporation have revealed that the permeability of helium through quartz glass is extremely high at room temperature, reaching up to $10^{-19}$ $cm^2/s$. This leads to a gradual increase in the partial pressure of helium within the photomultiplier tube, causing a decrease in the gas breakdown voltage and affecting the performance of the photomultiplier tube. After approximately six years, the partial pressure of helium inside the tube reaches the level of the ambient air.

After the GTAF facility was relocated to the Back-n experimental station, the 40 $BaF_2$ detection units were re-encapsulated to minimize the effects of silicone oil and the reflective layer. However, the photomultiplier tubes had been in use for over ten years. Due to the influence of helium, the energy resolution of the detection units had declined significantly. Figure 4 presents the energy resolution of the 40-channel detection units measured using a $^{22}Na$ source in December 2019. The average values were 59.16% ± 9.34% at 0.511 MeV and 33.96% ± 6.48% at 1.274 MeV.

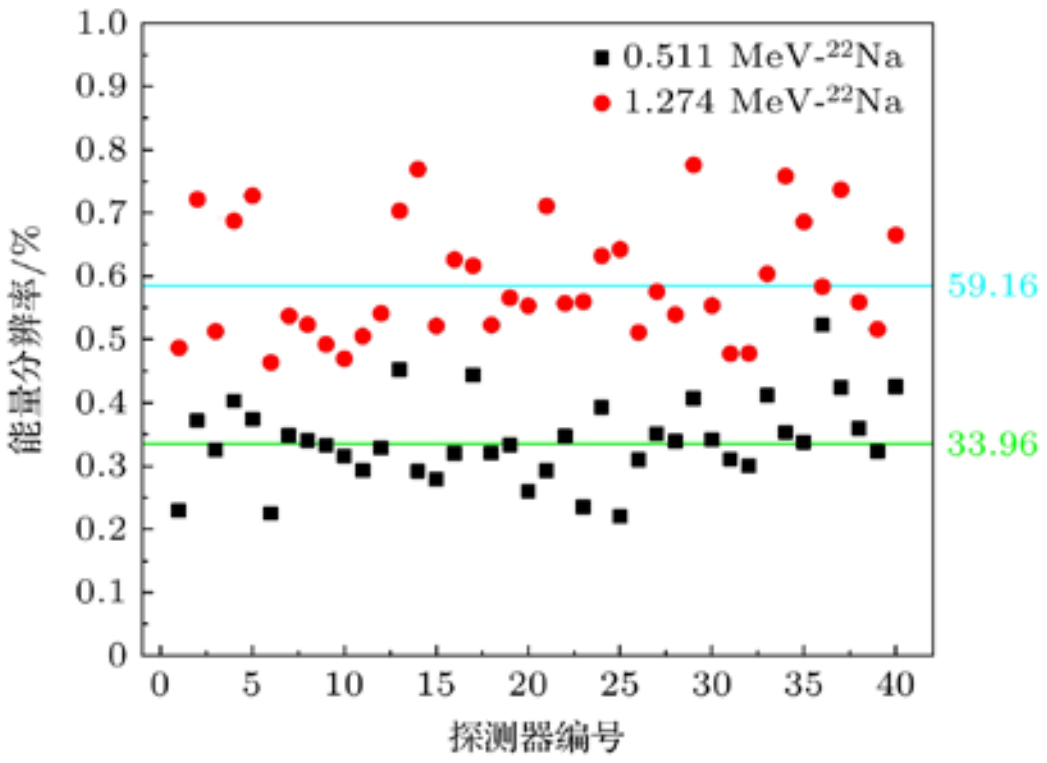

**Fig. 4 Energy resolution measurement of $^{22}Na$ with 40-channel $BaF_2$ detection units.**

Before each online measurement experiment, the detector performance is calibrated. If individual detection units exhibit anomalies, such as significantly degraded energy resolution, reduced signal amplitude, increased background, or abnormal waveforms, the units are re-encapsulated and tested to ensure normal operation. As shown in Figure 5, the energy resolution of the 40 detection channels remained stable over four years, meeting the requirements for online experiments. The two cascade $\gamma$ rays (1.173/1.332 MeV) from the $^{60}Co$ source could not be fully resolved; thus, the reported energy resolution corresponds to the combined full-energy peak at 1.253 MeV.

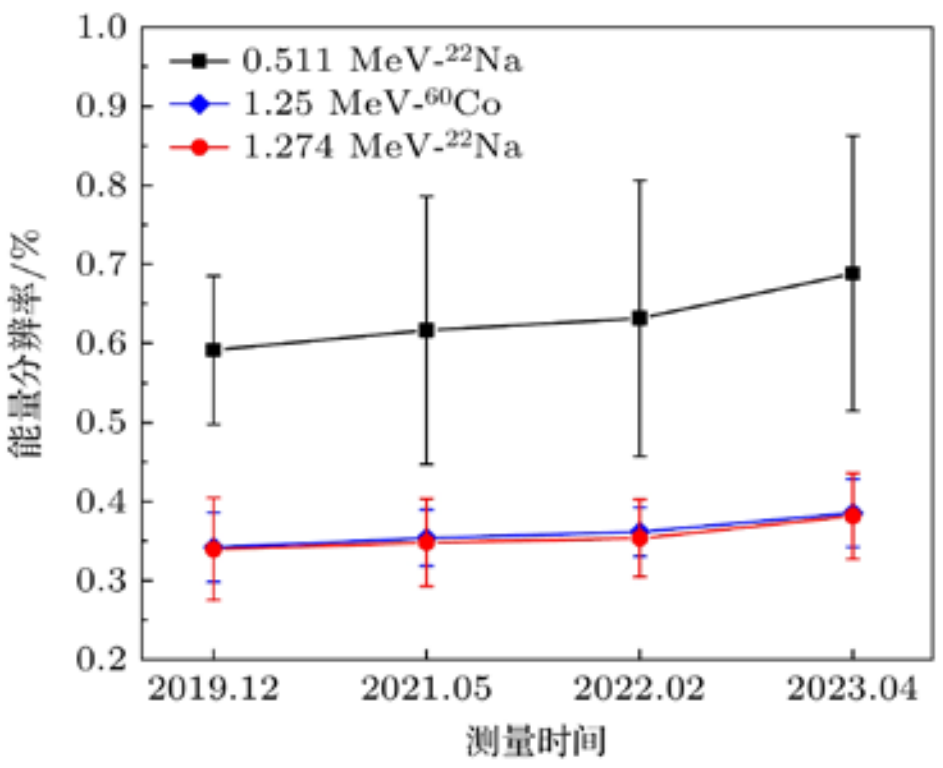

**Fig. 5 Variation in energy resolution of the 40-channel $BaF_2$ detection units.**

## 3.2 Multiplicity and Coincidence Time Window Settings

The fast component decay time of $BaF_2$ crystal scintillation light is 0.6 ns, and the time resolution of a single detection unit is <1 ns. Theoretically, cascade $\gamma$ rays produced by $(n,\gamma)$ reactions are detected simultaneously by different detection units. However, in experiments, time differences exist among signals from different detection units recorded by the shared electronics. These differences arise from variations in photomultiplier tube transit times, differences in signal transmission and processing times across channels, and uncertainties in ADC calibration and synchronization. Therefore, the trigger condition for an $(n,\gamma)$ event is defined as recording signals from two or more detection units within the coincidence time window (i.e., crystal multiplicity $M_\gamma \geq 2$). This approach reduces background contributions from scattered neutrons, in-beam $\gamma$ rays, $\alpha$ particles intrinsic to $BaF_2$ crystals, and natural environmental radiation.

If the coincidence time window of the shared electronics is set too narrowly, cascade $\gamma$ rays may be lost, affecting the acquisition of true $(n,\gamma)$ events. Conversely, if the window is set too widely, the probability of accidental coincidences between $\gamma$ rays and background increases. Figure 6 displays the counts of the resonance peak near 4.9 eV for the $^{197}Au$ sample obtained with different coincidence time windows (the electronic time setting step is 8 ns). As the time window widens, the resonance peak counts gradually increase. When the time window exceeds 64 ns, the counts show no significant change. Therefore, the coincidence time window for online experiments is set to 64 ns, with multiplicity $M_\gamma \geq 2$.

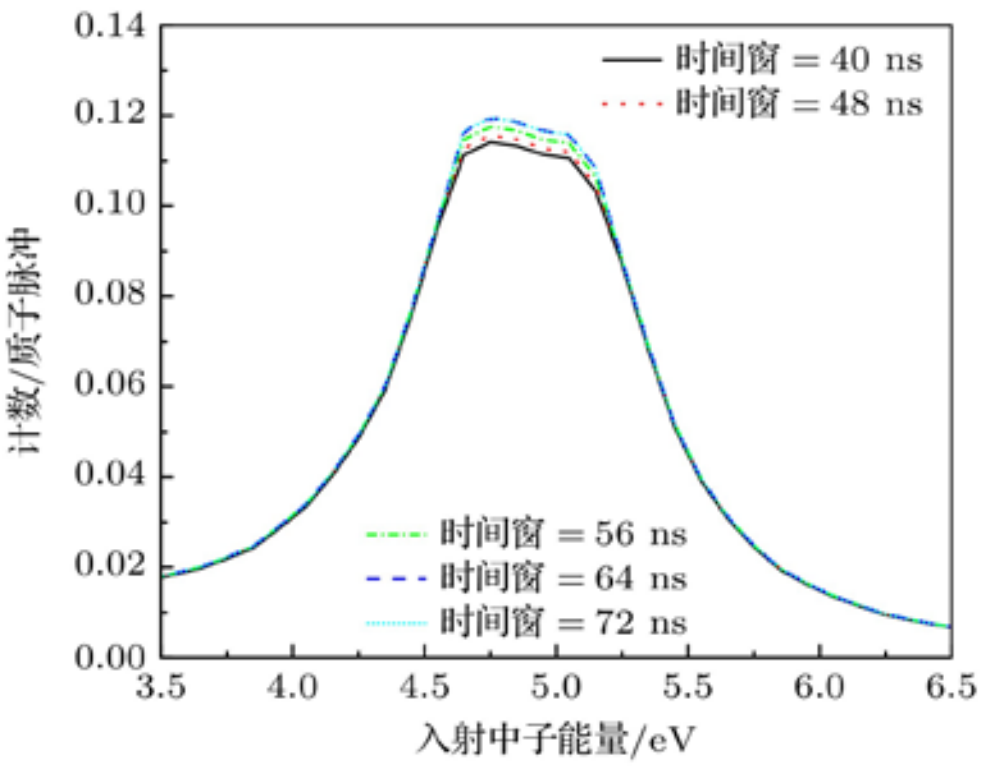

**Fig. 6 Count of resonance peak near 4.9 eV ($^{197}Au$).**

## 3.3 Setting the Summed Gamma-Ray Energy Threshold

Figure 7 presents the summed gamma-ray energy spectrum of the sample within the incident neutron energy range of 3.5 eV $E_n$<6.5 eV. This energy range encompasses the strongest resonance peak of $^{197}Au$, resulting in the most pronounced (n, γ) reaction. The peak at 6.5 MeV corresponds to the neutron binding energy of $^{197}Au$. The spectrum of $^{nat}C$ also reveals background signals arising from (n, γ) reactions between scattered neutrons and Ba isotopes in the detector units. These signals correspond to neutron binding energies of 4.7 MeV ($^{138}Ba$), 8.6 MeV ($^{137}Ba$), and 9.1 MeV ($^{135}Ba$). Setting a summed energy threshold is a critical method for background subtraction during data processing. Given the limited energy resolution of the $BaF_2$ detector units, we set the summed gamma-ray energy threshold to 3.5 MeV $\leq E_{sum} \leq$ 8 MeV, based on the 6.5 MeV neutron binding energy of $^{197}Au$.

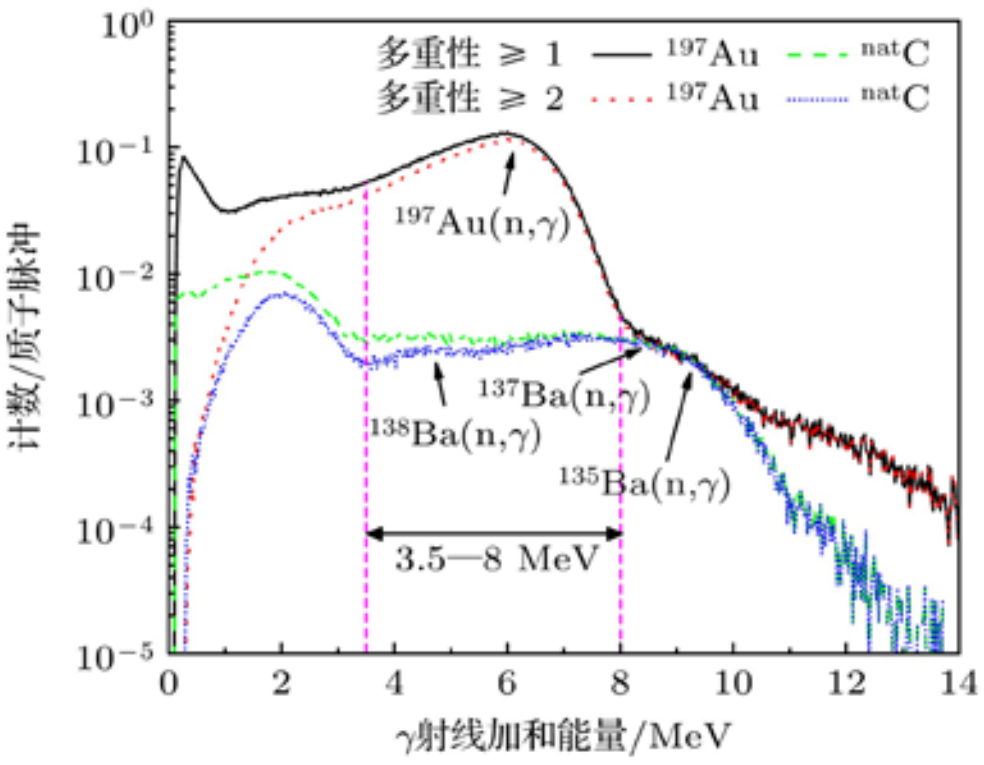

**Fig. 7 Sum energy spectra of γ rays for $^{197}Au$ and $^{nat}C$ measured by GTAF (3.5 eV $E_n$< 6.5 eV).**

## 3.4 Pipes and Neutron Absorbers

Scattered neutrons at the sample position constitute a significant background source in online experiments. Their capture by Ba isotopes in the GTAF apparatus interferes with the measurement of (n, γ) reaction yields for samples such as $^{197}Au$. We quantitatively analyze the impact of this scattered neutron background using neutron sensitivity, as shown in the following equation:

$$\frac{\varepsilon_{\mathrm{n}}}{\varepsilon_{\gamma}} = \frac{C_{\mathrm{C}}}{C_{\mathrm{Au}}} \frac{Y_{\gamma}^{\mathrm{Au}}}{Y_{\mathrm{n}}^{\mathrm{C}}}. \tag{5}$$

Neutron sensitivity is defined as the ratio of the efficiency for detecting scattered neutrons, $\varepsilon_{\mathrm{n}}$, to the efficiency for detecting (n, γ) reaction events, $\varepsilon_{\gamma}$. Here, $C_{\mathrm{C}}$ and $C_{\mathrm{Au}}$ represent the counts obtained by the GTAF facility for $^{\mathrm{nat}}\mathrm{C}$ and $^{197}\mathrm{Au}$ samples, respectively, after subtracting the empty sample background. $Y_{\gamma}^{\mathrm{Au}}$ and $Y_{\mathrm{n}}^{\mathrm{C}}$ denote the $^{197}\mathrm{Au}$(n, γ) reaction yield and the $^{12}\mathrm{C}$ elastic scattering yield, respectively, calculated using evaluated cross-section data from the Evaluated Nuclear Data File (ENDF)/B-VIII library.

During the first two online experiments with the GTAF facility, a titanium alloy beam window truncated the vacuum pipe of the neutron beam 1 m before entering the facility. Consequently, the neutron beam downstream of the window and the samples under test were exposed to air (see Figure 2(a)). To improve the signal-to-background ratio, the European TAC facility[44] placed neutron absorbers between the samples and the $\mathrm{BaF}_2$ detection units, which significantly reduced the background from scattered neutrons. Therefore, based on simulation calculations[45,46] and considering the actual structure and material costs of the GTAF facility, we fabricated a vacuum pipe and neutron absorbers. Comparative measurement experiments were conducted in February 2022.

As shown in Figure 8, the narrowest point at the neutron beam inlet and outlet of the GTAF facility is approximately 55 mm. Therefore, an aluminum alloy pipe with an outer diameter of 55 mm, an inner diameter of 51 mm, and a length of 1 m was installed in the center of the facility. Bellows connected both ends of this pipe to the neutron beam pipe, extending the vacuum state from the spallation target to the downstream neutron catcher to reduce background caused by air scattering. The sample was placed inside the vacuum pipe at the center of the GTAF facility. Similar to the TAC facility, the neutron absorber in the GTAF facility is a spherical shell with an outer radius of 100 mm and an inner radius of 50 mm. It leaves a 55-mm diameter space and is fixed to the vacuum pipe. Simulation results indicate that $^{6}\mathrm{Li}$ is the optimal material for the neutron absorber because it does not emit γ-rays after capturing neutrons. However, due to procurement constraints and cost considerations, the GTAF facility used boron-containing polyethylene (with a $\mathrm{B}_4\mathrm{C}$ mass fraction of 30%). Scattered neutrons at the sample position are primarily captured by $^{10}\mathrm{B}$ after moderation, emitting 0.48 MeV γ-rays. This background can be subtracted by setting a multiplicity threshold of $M_{\gamma} \geq 2$ and a γ-ray sum-energy threshold of $3.5\ \mathrm{MeV} \leq E_{\mathrm{sum}} \leq 8\ \mathrm{MeV}$.

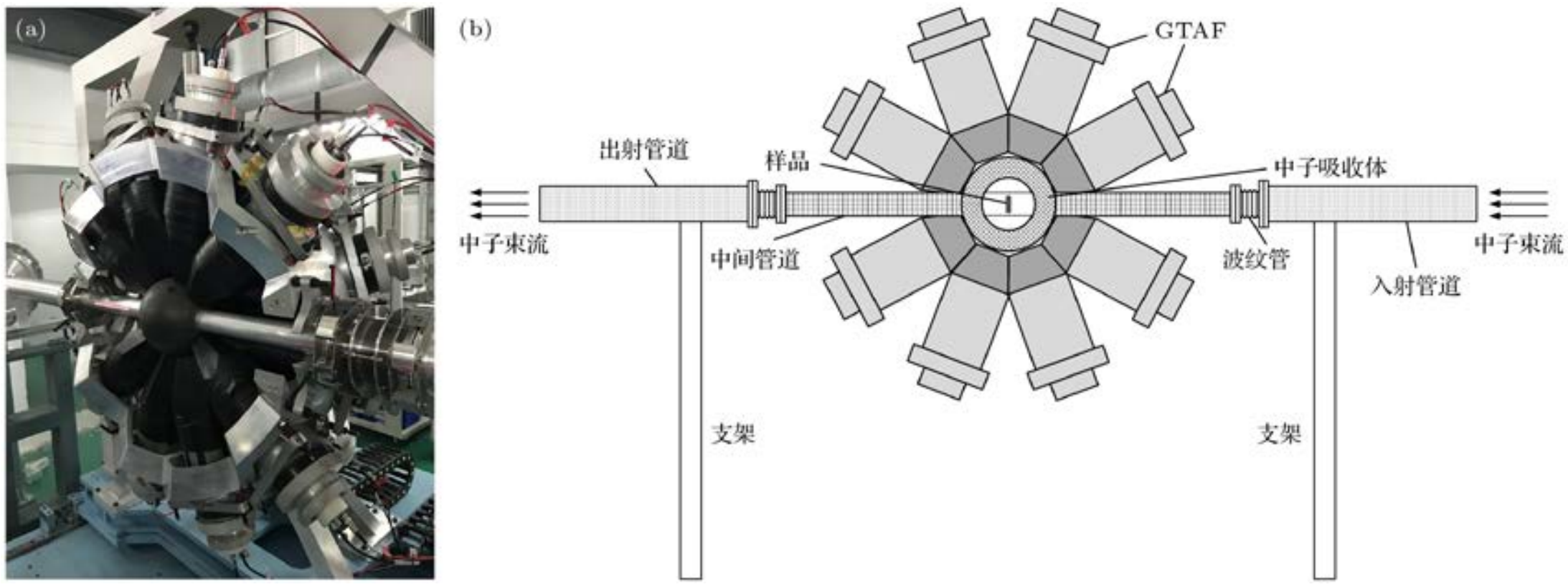

**Fig. 8 (a) Photograph of the vacuum pipeline and neutron absorber; (b) schematic diagram of the vacuum pipeline and neutron absorber.**

Neutron sensitivity is a key indicator of the signal-to-background ratio. Figure 9 compares the neutron sensitivities under four experimental conditions using a standard neutron beam spot with a diameter of 30 mm (Experimental Hall 2)[47]. These conditions include the sample in air, installation of a vacuum pipe, installation of a neutron absorber, and simultaneous installation of both the vacuum pipe and neutron absorber. The results indicate that neutron sensitivity decreases significantly when the vacuum pipe and neutron absorber are used. This configuration effectively reduces the background generated by scattered neutrons.

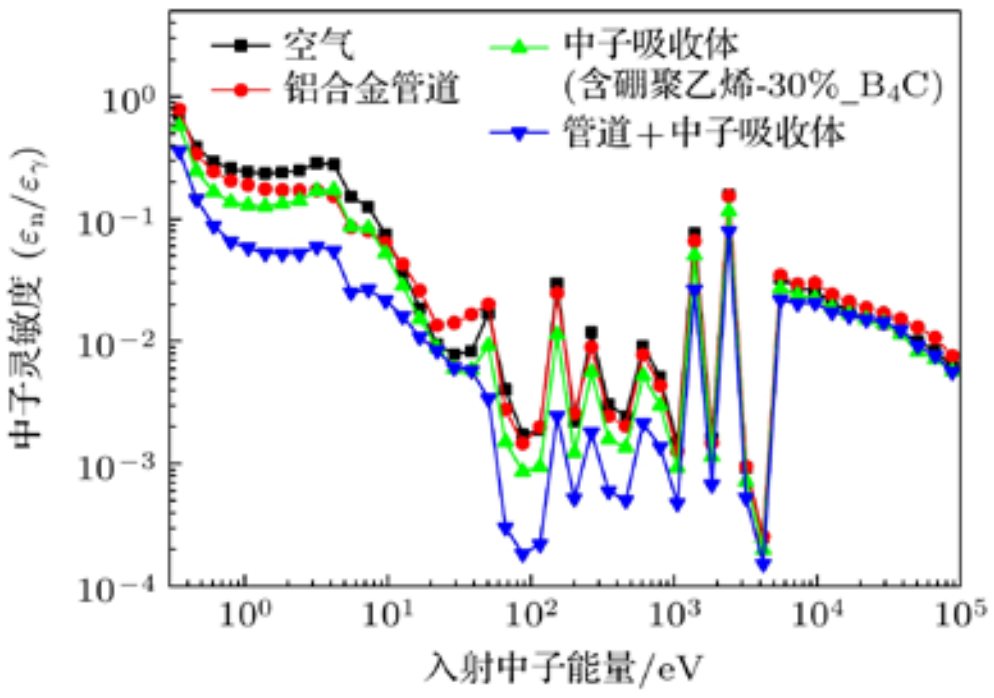

**Fig. 9 Comparison of neutron sensitivity under different experimental conditions.**

## 3.5 Comparison of Different Beam Conditions

During the online experiments, the proton power at the China Spallation Neutron Source increased continuously. Comparative analysis (see Figure 10) reveals that the neutron sensitivity remained stable under two experimental conditions: air and vacuum pipelines with neutron absorbers. Specifically, for the standard neutron beam spot ($\phi$30 mm), sensitivity showed no significant variation as proton power increased, with consistent results across trials. These findings also suggest that increasing the beam power to 200 kW or even 500 kW in the second phase of the spallation project will likely have minimal impact on online measurements using the GTAF device.

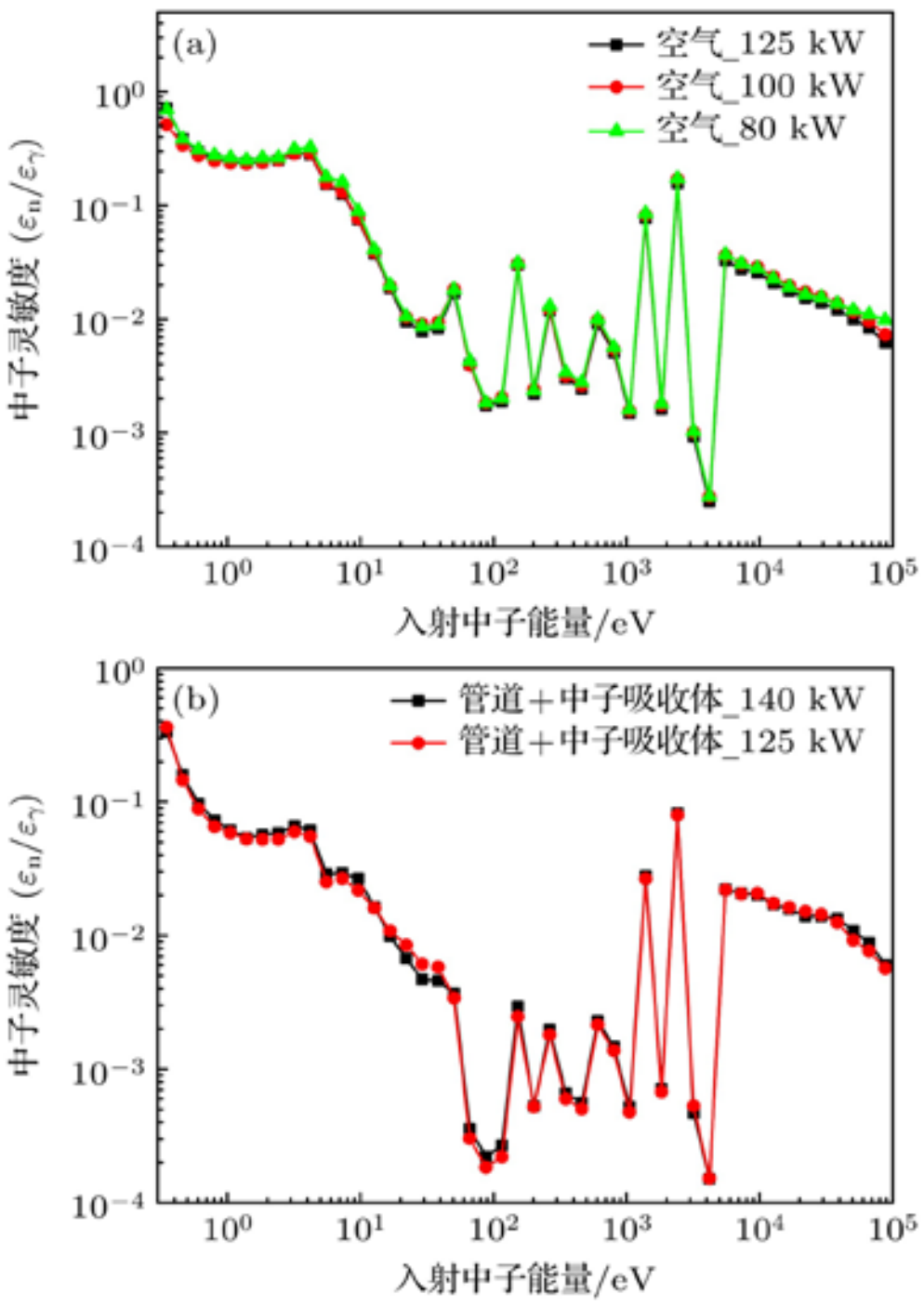

**Fig. 10 Comparison of neutron sensitivity at different accelerator powers: (a) Air; (b) pipeline + neutron absorber.**

To prevent the beam from directly striking the $BaF_2$ crystal, the neutron beam spot diameter must be <55 mm. The initial experiment employed an irregular $\phi$40 mm neutron beam spot[36]. This configuration increased the incident neutron flux, thereby raising the count rate of (n, γ) reaction events. However, this condition resulted in higher neutron sensitivity. This outcome likely occurred because the beam halo of the irregular $\phi$40 mm spot measured $\phi$49.8 mm. Consequently, some neutrons struck the sample holder directly, increasing the scattered neutron background. Furthermore, the beam profile lacked a distinct flat region and exhibited uneven intensity distribution, which adversely affected the uncertainty of the cross-section data.

During online experiments with the standard $\phi$30 mm neutron beam spot, the data acquisition system experienced significant dead time when the incident neutron energy exceeded 1 keV. Therefore, measurements were attempted using a small $\phi$3 mm beam spot. Its neutron flux was 1-2 orders of magnitude lower than that of the standard $\phi$30 mm spot. The comparative results in Figure 11 indicate that neutron sensitivity did not change significantly under air conditions. However, under conditions involving a vacuum pipe with a neutron absorber, the signal-to-background ratio deteriorated. Thus, the standard $\phi$30 mm neutron beam spot represents a more suitable experimental scheme.

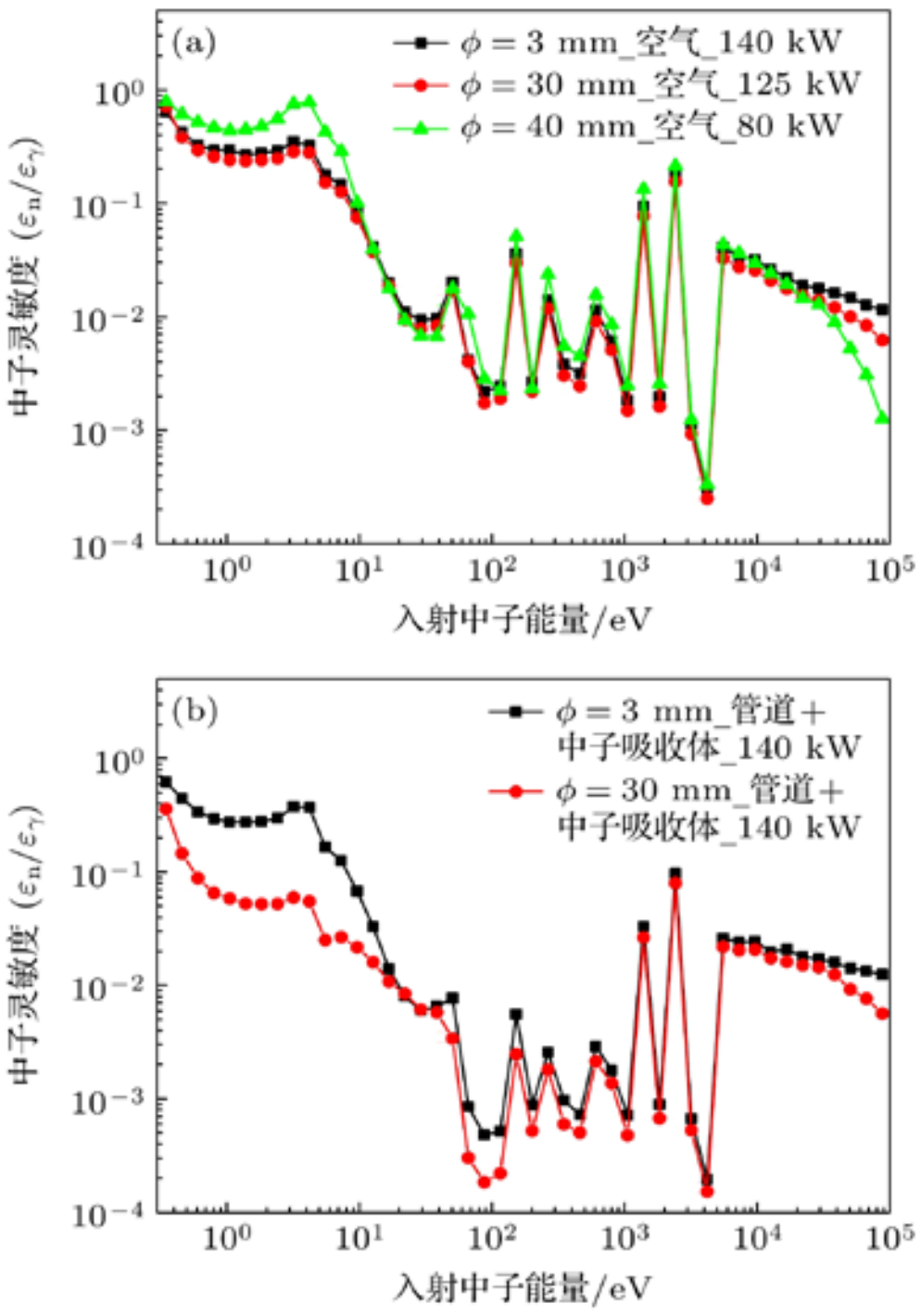

**Fig. 11 Comparison of neutron sensitivity for different neutron beam spots: (a) air; (b) pipeline with neutron absorber.**

# 4 Data Analysis and Processing

The discussion above established the experimental conditions for measuring $^{197}Au$ samples using the GTAF facility. The coincidence time window of the data acquisition system was set to 64 ns. The multiplicity threshold was $M_\gamma \geq 2$, and the γ-ray sum-energy threshold ranged from 3.5 MeV to 8 MeV ($E_{sum}$). A standard beam spot with a diameter of 30 mm ($\phi 30$ mm) was employed. The background sources for the online measurement of (n, γ) reaction cross-sections are as follows:

1) In-beam γ-rays;

2) α-particles from $BaF_2$ crystals;

3) Sample-independent background;

4) Environmental background;

5) Background from other reaction channels (primarily neutron elastic scattering in the energy region below 1 MeV).

## 4.1 In-beam γ-rays

In-beam γ-rays constitute a significant background source in $C_6D_6$ measurements of (n, γ) reaction cross-sections[33]. The scattering cross-section shapes of Pb and Au for γ-rays are consistent. In contrast, the scattering cross-section of $^{12}C$ for γ-rays is negligible. Therefore, the GTAF facility plans to use experimental data from $^{nat}Pb$ to subtract the in-beam γ-ray background. Figure 12 shows that the spectral shapes obtained from $^{nat}Pb$ and $^{nat}C$ measurements are nearly identical. This indicates that the background generated by in-beam γ-rays is minimal and negligible under the current experimental conditions. Experimental data obtained using a vacuum pipe and neutron absorbers show a reduction of 1-2 orders of magnitude. The resulting spectra are also smoother, which facilitates subsequent data processing.

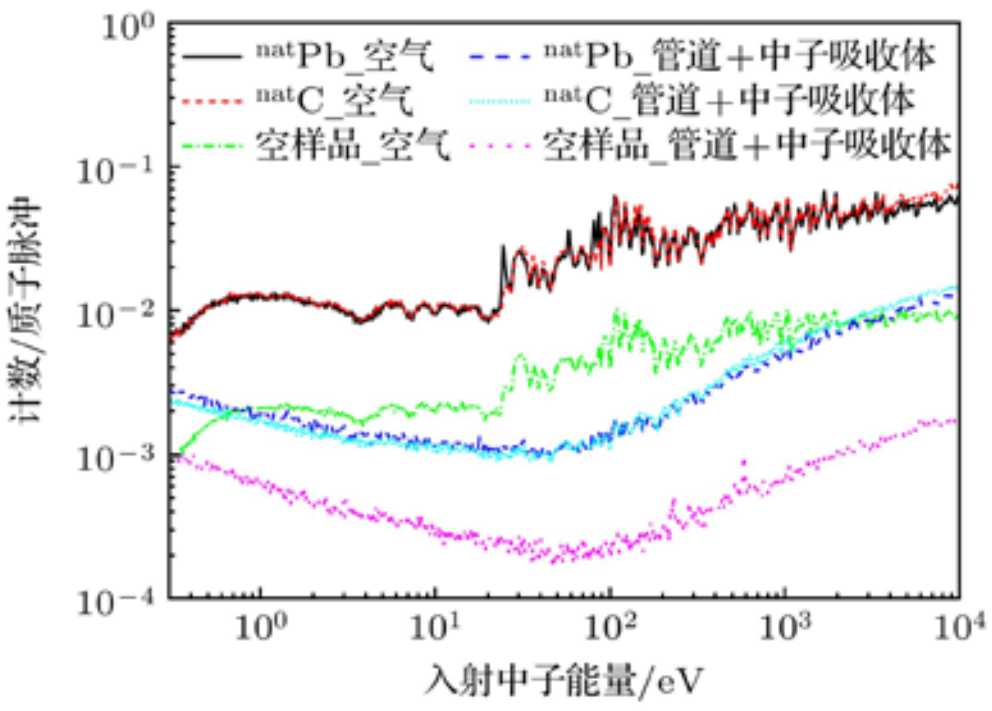

**Fig. 12 Experimental results of $^{nat}Pb$, $^{nat}C$, and the blank sample measured by GTAF.**

## 4.2 Removal of α-particle background

The $BaF_2$ crystal exhibits four primary energy levels of α-particle background, originating from the decay of Re, a group homolog of Ba. γ-rays generate both fast and slow scintillation components in $BaF_2$ crystals, whereas α-particles produce only the slow component. Leveraging this characteristic, we calculated the fast-to-total charge ratio[48] for each signal waveform from the $BaF_2$ detection units (with integration windows of 5 ns for the fast component and 2000 ns for the total component) to obtain two-dimensional spectra. Based on measurements using $^{22}Na$ and $^{60}Co$ sources (Figures 13(a) and (b)), we identified the α-background region for each $BaF_2$ detection unit (highlighted by red boxes). During online data processing, we first excluded the α-background events within these identified regions (Figure 13(c)).

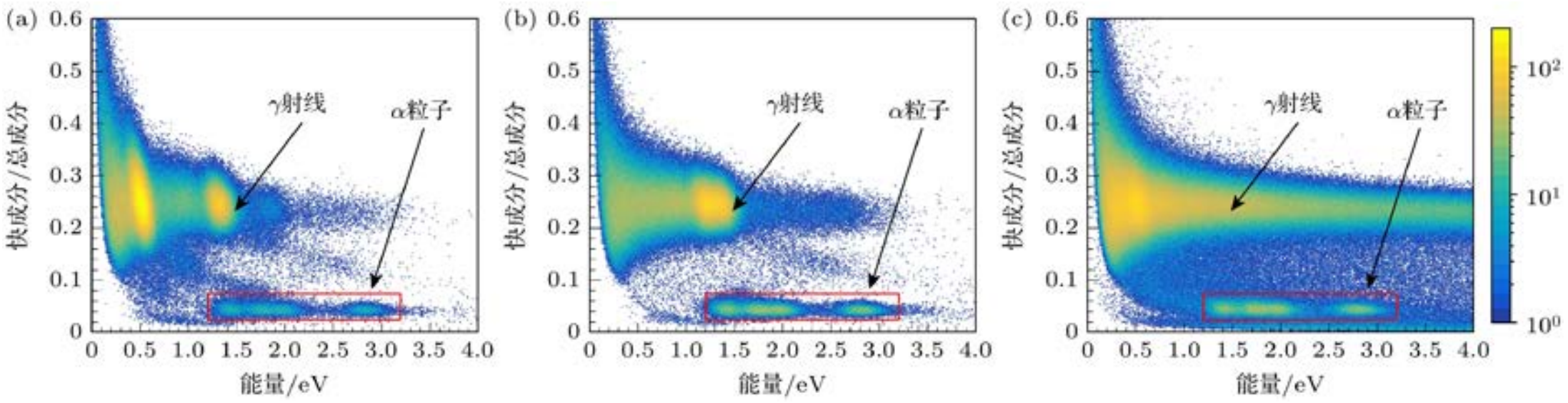

**Fig. 13 Energy of γ ray versus ratio of fast to total component spectrum: (a) $^{22}Na$; (b) $^{60}Co$; (c) $^{197}Au$.**

## 4.3 Multiplicity and Sum-Energy Constraints

In the incident neutron energy range of 0.3 eV $E_n<10$ keV, Figure 14 presents the multiplicity spectra under the condition of gamma-ray sum energies 3.5 MeV$\leq E_{sum} \leq$ 8 MeV. Figure 15 shows the gamma-ray sum-energy spectra for multiplicities $M_\gamma \geq 2$. Comparison reveals that using a vacuum pipe with neutron absorbers significantly reduces sample-independent background (measured with an empty sample) and background generated by scattered neutrons (measured with $^{nat}C$).

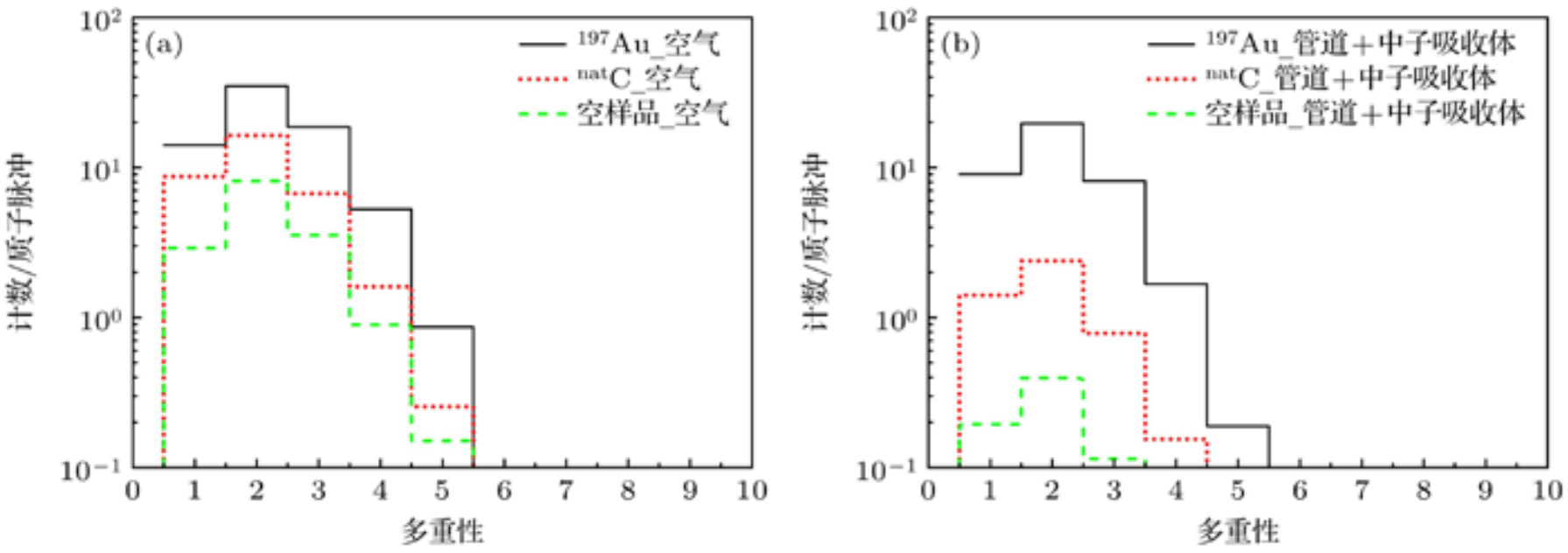

**Fig. 14 Comparison of multiplicity (0.3 eV $E_n$< 10 keV): (a) Air; (b) pipeline + neutron absorber.**

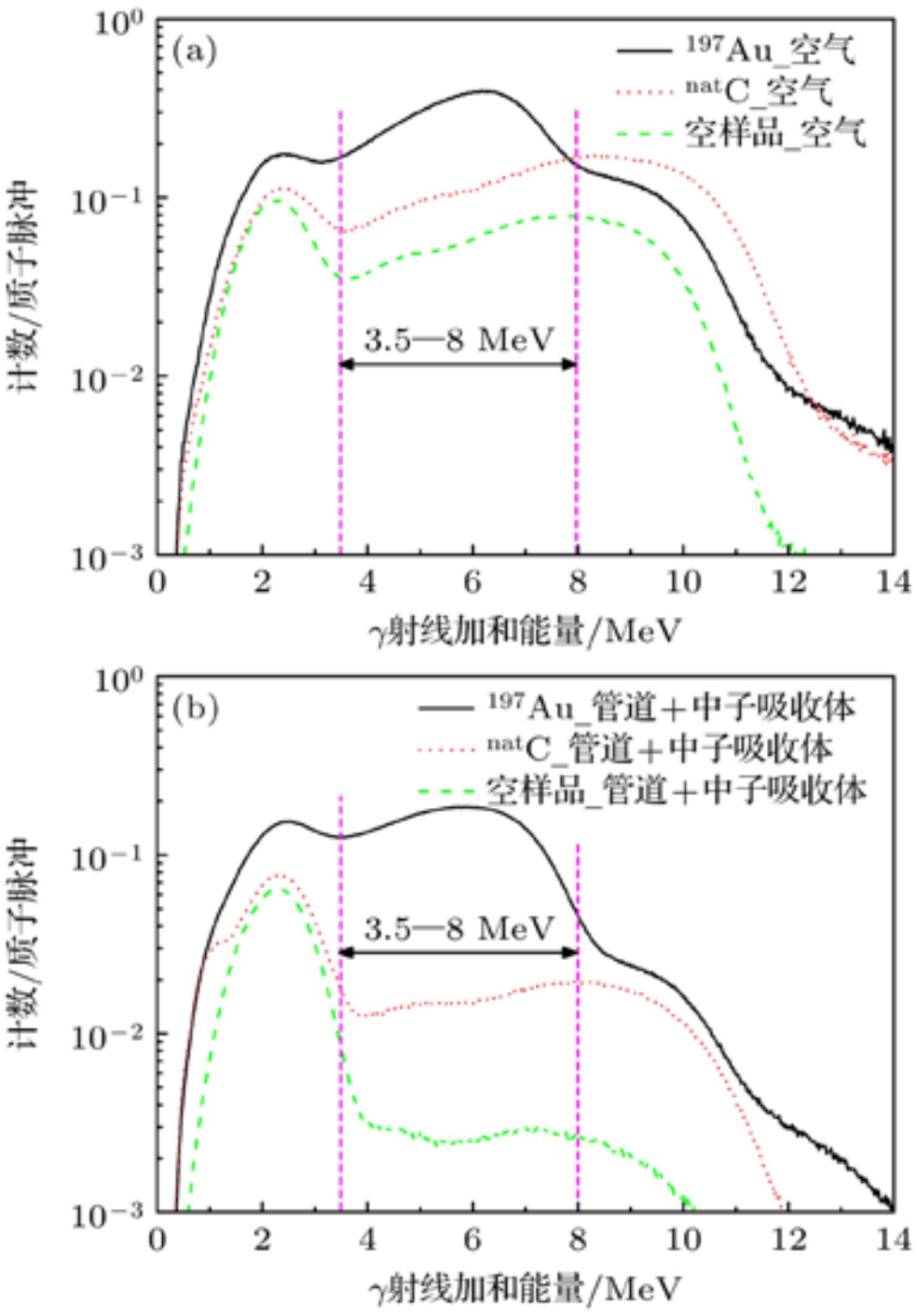

**Fig. 15 Comparison of γ-ray sum energy spectra (0.3 eV $E_n$< 10 keV): (a) Air; (b) pipeline + neutron absorber.**

## 4.4 Dead Time Correction

High instantaneous neutron flux induces pile-up effects in the data acquisition system. When the time interval between two signals is too short for the system to resolve them, particularly when a small signal overlaps with the tail of a preceding large signal, genuine (n, γ) events are lost. Therefore, dead time correction is necessary after subtracting the α background and applying multiplicity and sum-energy thresholds.

The dead time correction factor employs an extendable basic model. Based on findings from TAC studies[44], the second-order correction term is increased, as shown in Eq. (6):

$$f_{\mathrm{d}t(E_{\mathrm{n}})} = \frac{1+F_2\tau R_{(E_{\mathrm{n}})}}{1-\tau R_{(E_{\mathrm{n}})}}, \tag{6}$$

Here, $\tau$ denotes the dead time, corresponding to a coincidence time window of 64 ns; $R_{(En)}$ represents the count rate of the measured sample; and $F_2$ is the second-order correction term, with an average value of 0.2[44]. Figure 16 illustrates the dead time correction factors for $^{197}Au$. The results indicate that increasing the beam power causes the dead time correction factor to rise significantly with the count rate. Conversely, employing vacuum pipes and neutron absorbers effectively reduces the background from scattered neutrons, leading to a marked decrease in the dead time correction factor as the count rate drops. Substantial variations exist in dead time correction factors under different experimental conditions. Specifically, for neutron energies >1 keV, the correction value for experimental data measured in air exceeds 2%.

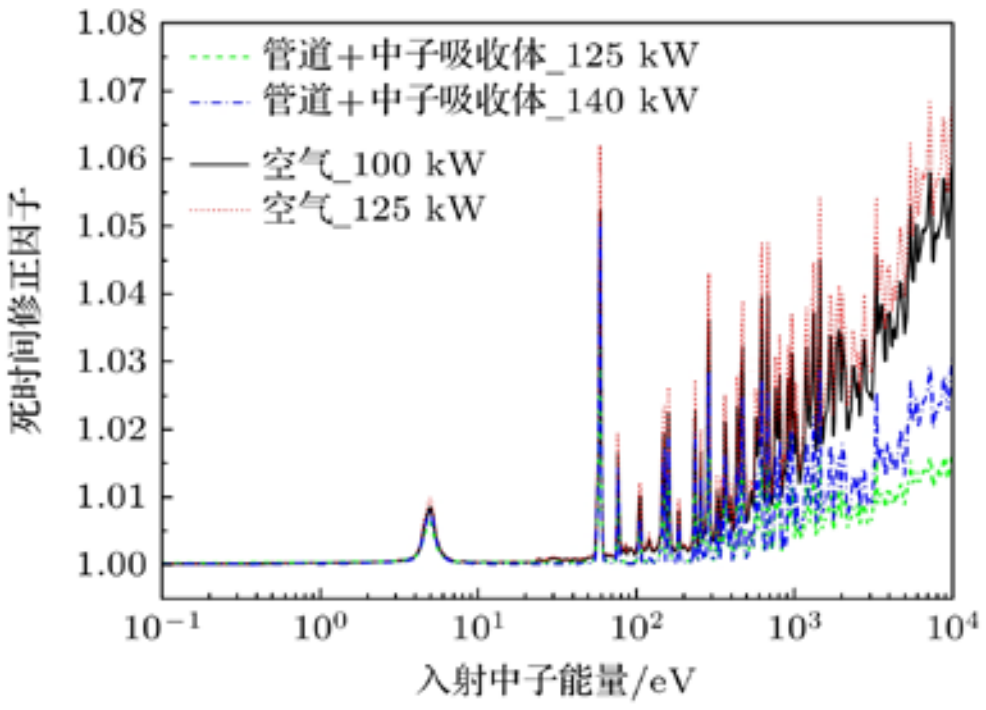

**Fig. 16 Dead time correction factor for $^{197}Au$.**

## 4.5 Background Subtraction

Figure 17 presents the experimental data for $^{197}Au$ after dead time correction, along with the composition of various background components:

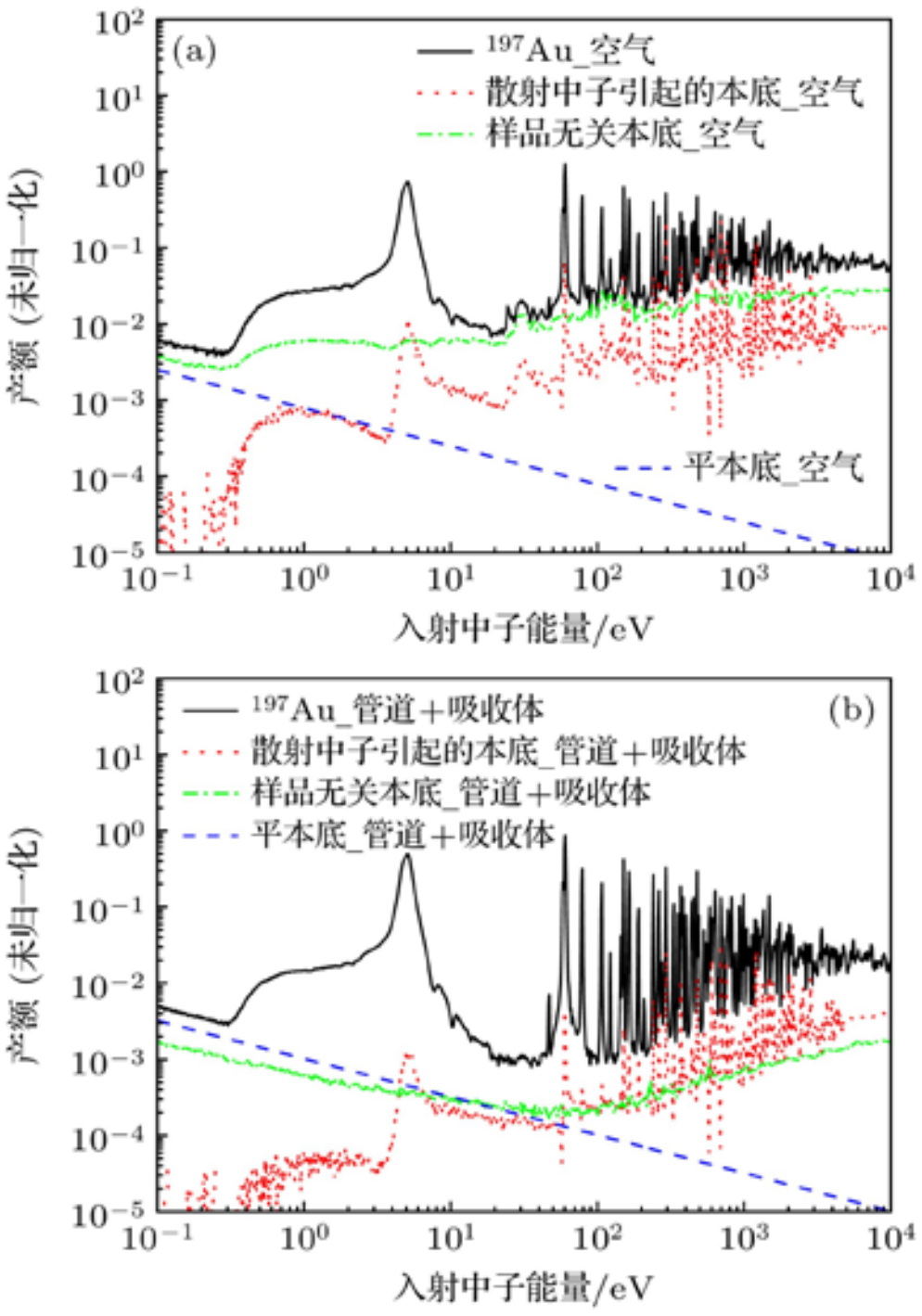

**Fig. 17 Measurement results and background composition of the $^{197}Au$ (n, γ) reaction: (a) air; (b) pipeline + neutron absorber.**

$$B_{(E_{\mathrm{n}})} = B_{\text{blank}} + B_{\text{flat}} + B_{\text{scatter}} . \tag{7}$$

First, the measurement data Bblank of the empty sample, which represents the sample-irrelevant background, is deducted. To prevent thermal neutrons and neutrons with lower energies from overlapping with the neutron beam in the next cycle in terms of flight time, a cadmium plate (thickness: 1 mm) is placed within the neutron beam window near the Back-n neutron switch. This can completely cut off neutrons with energy En< 0.3 eV. Therefore, the experimental data in this energy range is not generated by direct neutron reactions, but mainly comes from the environmental background. After deducting the sample-irrelevant background, the experimental data in the energy range En< 0.3 eV is linearly fitted to obtain the environmental background, or flat background, Bflat. Finally, by deducting the background Bscatter generated by elastic scattering between neutrons and the sample, we can obtain the following according to equation (8):

$$B_{\text{scatter}} = C_{\text{net}}^{\mathrm{C}} \frac{Y_{\mathrm{n}}^{\mathrm{Au}}}{Y_{\mathrm{n}}^{\mathrm{C}}}, \tag{8}$$

Here, $C_{\text{net}}^{\mathrm{C}}$ represents the experimental data for the $^{\text{nat}}\mathrm{C}$ sample after subtracting the empty sample background and flat background. $Y_{\mathrm{n}}^{\mathrm{Au}}$ and $Y_{\mathrm{n}}^{\mathrm{C}}$ denote the neutron elastic scattering yields for $^{197}\mathrm{Au}$ and $^{12}\mathrm{C}$, respectively, derived from evaluated data.

# 5 Analysis and Discussion of Experimental Results

The GTAF facility measured the experimental data for $^{197}\mathrm{Au}$ online. After subtracting various backgrounds, we combined these data with the Back-n neutron beam energy spectrum [49]. We then applied the saturated resonance method ($E_{\mathrm{n}}$ = 4.9 eV) to determine the normalization coefficient and obtain the yield $Y_{\{\gamma\}(E_{\mathrm{n}})}$ of the (n, γ) reaction. After accounting for self-shielding corrections, we obtained preliminary results for the $^{197}\mathrm{Au}$(n, γ) reaction cross-section:

$$\sigma_{\{\gamma\}} = Y_{\{\gamma\}(E_{\mathrm{n}})} \cdot \sigma_{\text{tot}} / [1 - \exp(-\rho_{\mathrm{s}} \sigma_{\text{tot}})], \tag{9}$$

Here, $\sigma_{\text{tot}}$ denotes the total cross section, and $\rho_{\mathrm{s}}$ represents the areal density of the $^{197}\mathrm{Au}$ sample.

Comparison with ENDF/B-VIII evaluated data (Figure 18) reveals distinct structures in the experimental data measured in air within the 20—40 eV energy range. These structures likely originate from the (n, γ) reaction resonance peaks of $^{135}\mathrm{Ba}$ in the $\mathrm{BaF_2}$ crystal. The configuration of the vacuum pipe and neutron absorber reduces scattered neutrons at the sample position. This setup significantly improves the peak-to-valley ratio in the resonance region, yielding better agreement between the experimental data and the evaluated values.

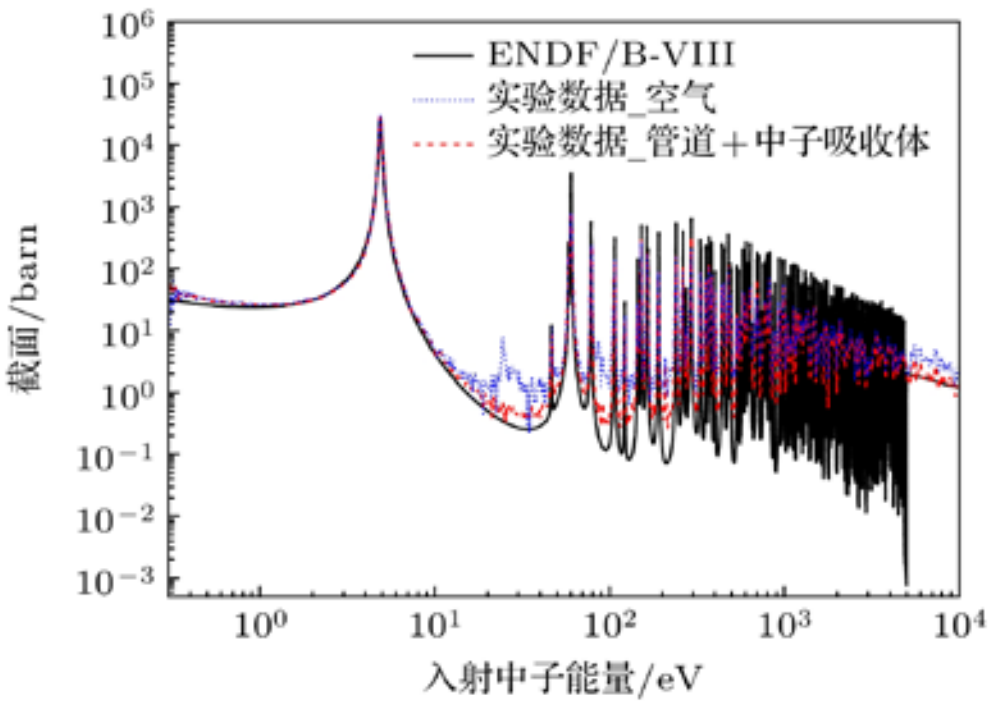

**Fig. 18 Comparison of experimental results for the $^{197}Au$ (n, γ) reaction cross section with evaluated libraries.**

# 6 Conclusion

This study investigated methods for measuring (n, γ) reaction cross-sections using the GTAF facility, based on experimental data from multiple online measurements at the Back-n beamline. The photomultiplier tubes had been in service for over ten years, leading to significant performance degradation and limited energy resolution for individual $BaF_2$ detection units. Over the nearly four years of experiments at Back-n, the energy resolution of the 40 $BaF_2$ detection units remained stable. Units with deteriorated performance were restored to meet online experimental requirements through repackaging. Analysis of experimental data near the strongest resonance peak of the $^{197}Au$ sample ($E_{\mathrm{n}}$ = 4.9 eV) determined the experimental conditions: a coincidence time window of 64 ns, multiplicity $M_γ \geq 2$, and summed γ-ray energy 3.5 MeV $\leq E_{\mathrm{sum}} \leq$ 8 MeV. These conditions were selected to reduce background noise from electronics, the natural environment, and (n, γ) reactions in other materials.

To further reduce background from scattered neutrons at the sample position, the vacuum pipe and neutron absorber were designed and optimized. The effectiveness of this scheme was verified by quantitatively analyzing neutron sensitivity and comparing experimental data under air conditions. The neutron sensitivity of the measurement results remained consistent as the accelerator beam power increased. Consequently, the planned increase in accelerator beam power to 500 kW in the second phase of the CSNS project is unlikely to significantly affect the signal-to-background ratio in online experiments. Given the sample diameter of $\phi$ 40 mm, the measurement results confirmed that neutron sensitivity is lower when the neutron beam spot is standardized to $\phi$30 mm. The "target-encapsulating-beam" approach reduces uncertainty caused by beam spot non-uniformity while maintaining an adequate count rate for (n, γ) reaction events.

Background components were subtracted from the $^{197}Au$ experimental data under two conditions: in air, and in a vacuum pipe (aluminum alloy) with a neutron absorber (boron-containing polyethylene). Preliminary yield spectra and cross-section data for the (n, γ) reaction were obtained using the saturated resonance peak normalization method combined with the Back-n neutron energy spectrum. Comparison showed that the scheme using a vacuum pipe with a neutron absorber significantly improved the signal-to-background ratio, yielding results closer to evaluated data. This scheme will be adopted for subsequent experiments.

Currently, the experimental data for $^{197}$Au measured by the GTAF facility agree well with evaluated data in the resolved resonance region, verifying the reliability of the measurement setup and method. Future work will optimize data processing methods: 1) Correcting detection efficiency $\varepsilon$ for different incident neutron energies by combining simulations with experiments; 2) Reducing uncertainty caused by the double-bunch neutron beam using spectrum unfolding algorithms, considering corrections for multiple scattering effects, and analyzing $^{197}$Au(n, γ) resonance parameters with the SAMMY code to obtain more precise cross-section data; 3) Quantitatively analyzing uncertainty items to determine the total uncertainty of the $^{197}$Au(n, γ) reaction cross-section data. The GTAF facility offers the advantage of nearly 4π solid angle coverage, achieving total γ-ray absorption. This facilitates the measurement of (n, γ) reaction cross-sections for nuclides with small sample masses and low cross-section values. In particular, it supports the measurement of (n, γ) reaction cross-sections for fissile nuclides such as $^{235}$U and $^{239}$Pu, allowing convenient subtraction of fission reaction background using anti-coincidence methods. These areas represent future research directions for the GTAF facility.